\documentclass[11pt,letterpaper]{article}
\usepackage[letterpaper,left=1.10in,right=1.10in,top=1in,bottom=.96in,
  headheight=15pt,headsep=17pt,footskip=30pt]{geometry}
\usepackage{amsmath,amssymb,amsthm,booktabs,microtype,xcolor,tikz,fancyhdr}
\usepackage[unicode,bookmarksnumbered]{hyperref}
\definecolor{ink}{RGB}{24,37,49}
\definecolor{teal}{RGB}{0,91,92}
\definecolor{muted}{RGB}{62,82,94}
\definecolor{rulegray}{RGB}{156,174,178}
\definecolor{wash}{RGB}{234,244,243}
\hypersetup{colorlinks=true,citecolor=teal,urlcolor=teal,linkcolor=teal,
 pdftitle={Finite share sizes in cyclic secret sharing},
 pdfsubject={Storage for five consecutive participants out of seven},
 pdfauthor={Thomas Julsgaard and Sarvesh Kapre}}
\newtheoremstyle{paper}{8pt}{5pt}{\itshape}{}{\bfseries\color{teal}}{.}{.48em}{}
\theoremstyle{paper}
\newtheorem{theorem}{Theorem}
\newtheorem{lemma}[theorem]{Lemma}
\newtheorem{corollary}[theorem]{Corollary}
\newcommand{\topic}[1]{\par\medskip\noindent{\bfseries\color{teal}#1.}\enspace}
\newcommand{\ask}[1]{\par\medskip\noindent{\bfseries\color{teal}#1}\enspace}
\newcommand{\gap}{\mathcal E}
\ifdefined\XeTeXversion
 \newcommand{\pdftextstart}[1]{}
 \newcommand{\pdftextstop}{}
\else
 \ifdefined\pdfliteral
  \newcommand{\pdftextstart}[1]{\pdfliteral direct {/Span << /ActualText #1 >> BDC}}
  \newcommand{\pdftextstop}{\pdfliteral direct {EMC}}
 \else
  \newcommand{\pdftextstart}[1]{}
  \newcommand{\pdftextstop}{}
 \fi
\fi
\newcommand{\ceil}[1]{%
  \mathopen{\pdftextstart{<FEFF2308>}\lceil\pdftextstop}#1%
  \mathclose{\pdftextstart{<FEFF2309>}\rceil\pdftextstop}}
\newcommand{\F}{\mathbb F}
\newcommand{\doi}[2]{\href{https://doi.org/#1}{#2}}
\newcommand{\figline}[1]{\par\smallskip\noindent\begin{minipage}{\linewidth}
 \small\color{muted}#1\end{minipage}\par\smallskip}
\newcommand{\figtag}[1]{\textbf{\color{teal}Figure #1.}\enspace}
\newcommand{\divider}{\par\smallskip{\color{rulegray}\hrule height .4pt}\smallskip}
\tikzset{seat/.style={circle,inner sep=0pt,minimum size=18.5pt,font=\normalsize},
 counted/.style={seat,fill=teal,text=white},
 omitted/.style={seat,fill=white,draw=ink,line width=.85pt},
 travel/.style={dashed,line width=.85pt,draw=muted}}
\newcommand{\wheel}[4]{%
\begin{minipage}[t]{.32\linewidth}\centering
\leavevmode\pdftextstart{(#4)}%
\begin{tikzpicture}[x=1cm,y=1cm]
\draw[rulegray,line width=.9pt] (0,0) circle (1.54);
\foreach \i in {0,...,6}{\coordinate (s\i) at ({90-\i*360/7}:1.54);}
\ifnum#2=0
 \foreach \a/\b/\d in {1/4/3,4/6/2,6/1/2}{
 \draw[travel] (s\a)--(s\b) node[midway,fill=white,inner sep=1.6pt,text=ink,font=\small\bfseries]{\d};}
\else
 \draw[travel] (s0)--(s#2) node[midway,fill=white,inner sep=2pt,text=ink,font=\small\bfseries]{#2};
\fi
\foreach \i in {0,2,3,5}{\pgfmathtruncatemacro{\j}{mod(7+\i+#1,7)}
 \node[counted] at (s\j) {\j};}
\foreach \i in {1,4,6}{\pgfmathtruncatemacro{\j}{mod(7+\i+#1,7)}
 \node[omitted] at (s\j) {\j};}
\end{tikzpicture}\pdftextstop\par
{\small\bfseries #3\par}
\end{minipage}}
\begin{document}
\color{ink}
\setlength{\abovedisplayskip}{6pt plus 2pt minus 1pt}
\setlength{\belowdisplayskip}{6pt plus 2pt minus 1pt}
\setlength{\abovedisplayshortskip}{3pt}
\setlength{\belowdisplayshortskip}{4pt}
\thispagestyle{plain}
\begin{center}
{\LARGE\bfseries Finite share sizes in cyclic secret sharing\par}
\vspace{8pt}
{\large Thomas Julsgaard \qquad Sarvesh Kapre\par}
\vspace{3pt}
{\small\color{muted}Independent researchers \quad $\cdot$ \quad 25 December 2026}
\end{center}
\divider
\noindent\begin{minipage}{\linewidth}
\small
\textbf{Abstract.}
Seven participants sit in a circle. A group can recover the secret if it contains
five consecutive participants. Every other group learns nothing.
For every finite perfect scheme we prove that the average share entropy strictly
exceeds $50/33$ times the secret entropy. The proof rules out equality on a
six-participant path before averaging over the circle. This also tells us
where the larger shares must lie. For a uniform 33-bit secret, at least two
participants need 51 bits or more of fixed-length storage. If exactly two do,
they are neighbors. For linear schemes with full support on the dealer inputs
and a uniform secret in $K^d$ over a finite field $K$, the minimum largest share width is
$\ceil{8d/5}$ field symbols.
\end{minipage}
\divider
\section{Can one participant store all the extra bits?}\label{sec:intro}
Seven people sit in a circle. Any five in a row must be able to recover
a secret chosen uniformly from all 33-bit strings. A group with no such
five must learn nothing. Six people can store 50 bits each.
Can unlimited storage for the seventh make this work?

Julsgaard's bound \cite{tj} puts the average share entropy at 50 bits or
more. Kapre \cite{sk} showed that someone must store more than 50 bits.
Both bounds allow all the extra bits to sit in a single share. Why
should anyone else need more space?

\topic{Look at just four seats}
Number the seats clockwise from 0 to 6. The four people at $0,2,3,5$
learn nothing about the secret, even together. Yet at least one of them
needs more than 50 bits. We prove this for every rotation of the four
seats in Theorem~\ref{th:circle}. Turn the pattern until the person with
unlimited storage sits outside it. One of the other six must also have
room for more than 50 bits. So the answer is no.

\begin{center}
\wheel{0}{0}{The four filled seats}{Filled seats 0, 2, 3, 5. Hollow seats 1, 4, 6 have gaps of 3, 2, 2 steps.}\hfill
\wheel{1}{2}{Seats 0 and 2 left out}{Hollow seats 0, 2, 5. The marked gap is two steps.}\hfill
\wheel{6}{3}{Seats 0 and 3 left out}{Hollow seats 0, 3, 5. The marked gap is three steps.}
\end{center}
\figline{\figtag{1}In each drawing, someone in a filled seat needs more than 50 bits.
Numbers on dashed lines count steps along the shorter arc between hollow seats.}

\ask{What if two people have extra space?}
Look at the three hollow seats on the left. Their gaps are $3,2,2$ steps,
including the gap through seat 0. Any two nonneighbors are two or three
steps apart. We can rotate the pattern to leave them both out, as in
the other two drawings. No two hollow seats are neighbors. If only
two participants can exceed 50 bits, they must sit next to each other.
We do not know whether two such shares suffice.
\newpage
\section{The inequality for four seats}\label{sec:placement}
Line up the seats from 0 to 6. The group $5,6,0,1,2$ must learn nothing.
Join the ends and the very same group must recover the secret.
Herranz and S\'aez \cite{hs} asked whether closing the line could
raise the cost. For five consecutive participants out of seven,
the optimal ratio of largest share size to secret size on the line
is $3/2$ \cite[Theorem 6]{hs}. Julsgaard \cite{tj} proved that the
circle costs more.

\topic{The model}
Write $S$ for the secret, $X_i$ for the share at seat $i$ and $X_A=(X_i)_{i\in A}$.
All variables are finite. Write $\operatorname{supp}Y$ for the possible values of $Y$.
We measure uncertainty in bits using Shannon entropy. Put
$h=H(S)>0$ and $H_i=H(X_i)$. We allow nonuniform secrets unless specified.
For conditional entropy and conditional mutual information we use
\[
 H(Y\mid T)=H(Y,T)-H(T),\qquad I(Y;Z\mid T)=H(Y\mid T)-H(Y\mid Z,T).
\]
Here $H(Y\mid T)$ measures uncertainty left given $T$, and $I(Y;Z\mid T)$ is the amount that observing $Z$ removes. We omit $T$ when there is no conditioning. A scheme is \emph{perfect} if
$H(S\mid X_A)=0$ for each qualified group $A$ and $I(S;X_A)=0$ for every
unqualified group. Here a group is qualified precisely when it contains
five consecutive participants.

\begin{theorem}[Seven participants]\label{th:circle}
For every finite perfect scheme on this circle and every $s$ modulo seven,
\begin{equation}\label{eq:local}
 25(H_s+H_{s+5})+8(H_{s+2}+H_{s+3})>100h .
\end{equation}
Consequently $\frac17\sum_{i=0}^6 H_i>(50/33)h$.
\end{theorem}
\noindent
Each entropy has total weight $25+8+8+25=66$ in the sum over rotations.
Dividing the sum by $7\cdot66$ gives the average bound. For the stronger conclusion, call a share
\emph{large} if $H_i>50h/33$. If none of the four shares in \eqref{eq:local}
were large, the left side would be at most $66(50h/33)=100h$.

For $h=33$ the strict inequality reads $25H_0+8H_2+8H_3+25H_5>3300$
at $s=0$. Four shares of at most 50 bits each would give at most 3300.
A fixed-length string of $b$ bits has entropy at most $b$, so a large
share needs at least 51 bits. This proves the claim behind Figure~1.
If only two participants have that much room, both must hold large shares.

\ask{Why look at a path?}
Fix share 6. The remaining seats form a path. Suppose we already
know shares 3 and 4. Seat 5 can now recover the secret with seat 0
or with seat 2. How much space does it need to do both jobs?

If shares 0 and 2 are independent given 3 and 4, seat 5 needs at
least $2h$ bits of entropy. The two ends of a symmetric path would
then use up the entire $100h$ in \eqref{eq:local}. We will show that
equality forces just this independence. The key is to draw twice from
the conditional law of share 1 and ask when the first draw helps
predict the second (Sections~\ref{sec:path}--\ref{sec:strict}).

\topic{What is new}
For uniform secrets, Kapre \cite{sk} proved
\mbox{$\max_i\log_2|\operatorname{supp}X_i|>(50/33)h$} on the circle.
We rule out equality on the path
(Theorem~\ref{th:path}) \emph{before} averaging over rotations.
This lets us locate large shares. The linear result
(Theorem~\ref{th:width}) combines Julsgaard's ratio $8/5$ with the
integer encoders of \cite{sk}. For arbitrary schemes it remains to
decide whether the ratio can approach $50/33$.
\newpage
\section{Two ways to recover the same secret}\label{sec:path}
A group contains five consecutive participants exactly when all the seats it
leaves out fit inside a pair of neighbors. Fix $X_6$ at a value of positive
probability. Now we may leave out $0$ and $1$ together, but not $0$ and $5$.

\begin{center}
\leavevmode\pdftextstart{(Fix share 6. The path runs from 0 to 5 with weights 25, 0, 8, 8, 0, 25.)}%
\begin{tikzpicture}[x=1cm,y=1cm]
\foreach \i in {0,...,6}{\coordinate (t\i) at ({90-\i*360/7}:1.18);}
\draw[line width=1.1pt,teal] (t0)--(t1)--(t2)--(t3)--(t4)--(t5);
\draw[travel] (t5)--(t6)--(t0);
\foreach \i in {0,...,5}{\node[omitted] at (t\i) {\i};}
\node[seat,fill=ink,text=white] at (t6) {6};
\node[muted] at (2.83,.37) {Fix $X_6$};
\draw[->,line width=.7pt,muted] (1.82,0)--(3.84,0);
\draw[teal,line width=1.3pt] (4.58,0)--(12.08,0);
\foreach \i in {0,2,3,5}{\node[counted] at ({4.58+1.5*\i},0){\i};}
\foreach \i in {1,4}{\node[omitted] at ({4.58+1.5*\i},0){\i};}
\foreach \i/\w in {0/25,1/0,2/8,3/8,4/0,5/25}
 {\node[font=\small] at ({4.58+1.5*\i},-.73) {\w};}
\node[muted,font=\small\itshape] at (8.33,.78) {Pairs we may leave out};
\node[muted,font=\small\itshape] at (8.33,-1.23) {Weights in the bound};
\end{tikzpicture}\pdftextstop
\end{center}
\figline{\figtag{2}Each edge marks a pair we may omit. For example, with share 6 fixed,
seats 2 through 5 can recover the secret. The filled seats mark positive weights.
Together they leave out 1 and 4, so they cannot recover the secret.}
On $P=\{0,\ldots,5\}$ the minimal qualified sets are therefore
$P\setminus\{i,i+1\}$ for $0\le i<5$. We call this the \emph{path rule}.
Since $\{6\}$ is unqualified, fixing $X_6$ preserves the law of $S$.
If $A\cup\{6\}$ is qualified, its decoder can use the fixed share.
Otherwise $(X_A,X_6)$ is independent of $S$, so $X_A$ still gives no
information about $S$ after conditioning.

\topic{The path inequality}
For any perfect scheme on this path, write
\begin{equation}\label{eq:gap}
 \gap=25(H_0+H_5)+8(H_2+H_3)-100h .
\end{equation}
Julsgaard \cite[Lemma 6.1]{tj} proved $\gap\ge0$. We will prove $\gap>0$.
Here $X_i$ denotes the share in the path scheme.
We may assume all entropies are invariant under reflection $i\mapsto5-i$.
Give each participant a second share from an independent copy of the
scheme in reverse order. The new secret is the pair of secrets. This
preserves perfectness and doubles both $\gap$ and $h$.

\ask{What does participant 5 contribute?}
Suppose we know $C=(X_3,X_4)$. Neither $X_5$ nor $(X_0,X_2)$ reveals
anything about $S$ given $C$. Yet $X_5$ with \emph{either} $X_0$ or $X_2$
recovers $S$. Indeed, the groups $\{0,3,4,5\}$ and $\{2,3,4,5\}$
leave out $\{1,2\}$ and $\{0,1\}$ respectively, whereas $\{0,2,3,4\}$
leaves out the nonadjacent pair $\{1,5\}$.

For $u=0,2$, expand $I(X_u;X_5,S\mid C)$ in both orders.
Privacy and recovery give
\[
 I(X_u;X_5\mid C,S)=I(X_u;X_5\mid C)+h\ge h.
\]
Adding these inequalities can count some information twice. Write
$J=I(X_0;X_2\mid C)$. By privacy, $I(X_0;X_2\mid C,S)=J$, so
\begin{align*}
 2h&\le I(X_0;X_5\mid C,S)+I(X_2;X_5\mid C,S)\\
   &= I(X_0,X_2;X_5\mid C,S)+J-I(X_0;X_2\mid C,S,X_5)\le H_5+J .
\end{align*}
\noindent
If $J=0$, each endpoint needs at least $2h$ by reflection. The endpoints
alone would then contribute at least $100h$ in \eqref{eq:gap}, leaving
no room at equality for the two middle shares. Our aim is therefore to
show that $\gap=0$ would force $J=0$.
\newpage
\section{Recovering Julsgaard's bound on the path}\label{sec:weak}
How could equality in a size bound force two shares to be independent?
We will write $\gap$ as a sum of nonnegative terms. One of them measures
how well a sample of share 1 predicts another sample when we hide one
of its neighbors. To see this term we keep the actual random variables
throughout Julsgaard's calculation.

\subsection{What can the two neighbors tell us about seat 1?}
Continue with the symmetric path and $C=(X_3,X_4)$.
The shares at 0 and 2 are the neighbors of seat 1. How much does each
of them tell us about $X_1$ once we already know the other? Write
\[
 J=I(X_0;X_2\mid C),\qquad
 D=I(X_1;X_0\mid X_2,C)+I(X_1;X_2\mid X_0,C).
\]
If both neighbors tell us the same thing about $X_1$, each may have
nothing left to add once we know the other. So $D$ can vanish even
though the pair tells us something.

Let $B=(X_0,X_2,C)$. Generate an observation from $B$ using fresh
independent randomness, and let $W$ consist of $C$ and this observation.
We will choose the observation later. Define
\begin{align*}
 A(W)={}&I(X_1;X_0,X_2\mid W)\\
        &+I(W;X_0\mid X_2,C)+I(W;X_2\mid X_0,C).
\end{align*}
The first term measures what the pair still tells us about $X_1$ after
seeing $W$. The last two charge for what $W$ itself reveals about each
neighbor given the other. When $W=C$ there is no charge. When $W=B$ there
is nothing left to learn, but the charge may be large.

\begin{lemma}[Path estimate]\label{lem:one}
On the symmetric path, every such finite $W$ satisfies
\begin{equation}\label{eq:one}
                 \gap \ \ge\ 20D+2J-8A(W).
\end{equation}
\end{lemma}
\begin{proof}
Let $G(W)$ be the sum of the 30 weighted Shannon terms in
Appendix~\ref{app:cert}. We multiply the weights in Julsgaard's table
\cite[Appendix B, Table 5]{tj} by 66. Expanding the 28 conditional mutual
informations and two conditional entropies gives
\begin{equation}\label{eq:identity}
 G(W)=\gap-20D-2J+8A(W).
\end{equation}
Julsgaard's extension of the entropy profile imposes $H(W\mid B)=0$.
Our random observations need not satisfy this constraint. Write
$c=H(W\mid B)$. Once $B$ is known, seeing any other original
variables leaves that entropy unchanged. For instance,
\[
 I(W;X_0\mid X_2,C)=H(W\mid X_2,C)-c .
\]
The last two terms of $8A(W)$ therefore contribute $-16c$ in all.
Only three terms of $G(W)$ contribute to this coefficient. They give
\[
                      -8c+22c-30c=-16c .
\]
Thus the extra randomness cancels in \eqref{eq:identity}.
Appendix~\ref{app:cert} gives all the coefficients. Each of the 30
terms is nonnegative, so $G(W)\ge0$, proving \eqref{eq:one}.
\end{proof}
\noindent
The estimate works for \emph{every} such observation. We are free to try
several choices of $W$ on the same path, without changing $\gap$, $D$ or $J$.
\newpage
\subsection{Why four draws?}\label{sec:draws}
By Lemma~\ref{lem:one}, it suffices to have $8A(W)\le20D+2J$.
We can meet this target on average. Each new draw may tell us more
about $X_1$, but it may also increase the charge. The coefficients
of $D$ and $J$ tell us when to stop.

For an integer $m\ge1$, given $B=(X_0,X_2,C)$, draw $R_1,\ldots,R_m$ independently from the
conditional law of $X_1$, independently of all original variables given
$B$. This is the finite copy lemma \cite[Lemma 1]{cs}. We copy only
$X_1$. Put $W_i=(C,R_1,\ldots,R_i)$ and set
\[
 J_i=I(X_0;X_2\mid W_i),\qquad
 D_i=I(X_1;X_0\mid X_2,W_i)+I(X_1;X_2\mid X_0,W_i).
\]
Then $W_0=C$, $J_0=J$ and $D_0=D$. To compare $D_i$ with $D$,
expand $I(X_1;X_0,W_i\mid X_2,C)$ in two orders. Since
$I(X_1;W_i\mid B)=0$, this gives
\[
 I(X_1;X_0\mid X_2,C)
 = I(X_1;W_i\mid X_2,C)+I(X_1;X_0\mid X_2,W_i).
\]
Interchange 0 and 2 and add the two identities. We obtain
\begin{equation}\label{eq:loss}
 D-D_i=I(X_1;W_i\mid X_0,C)+I(X_1;W_i\mid X_2,C)\ge0.
\end{equation}

\topic{One more draw}
Subtracting $D_i$ from $I(X_1;X_0,X_2\mid W_i)$ leaves
$J_i-I(X_0;X_2\mid W_i,X_1)$. Since $X_1$ and $R_{i+1}$ have the same joint law with
$(X_0,X_2,W_i)$, the last term is $J_{i+1}$. Hence
\begin{equation}\label{eq:chain}
 I(X_1;X_0,X_2\mid W_i)=D_i+J_i-J_{i+1}\qquad(0\le i<m).
\end{equation}
Expanding the charge for previous draws by the same substitution gives
\[
 I(W_i;X_0\mid X_2,C)=\sum_{j=0}^{i-1} I(X_1;X_0\mid X_2,W_j).
\]
Exchange 0 and 2 and add. The two charges sum to $\sum_{j<i}D_j$.
Together with \eqref{eq:chain} this gives
\[
 A(W_i)=J_i-J_{i+1}+\sum_{j=0}^{i}D_j .
\]

\topic{The stopping point}
With $m$ draws the differences telescope to $J-J_m$.
The sum counts $D_0$ exactly $m$ times, $D_1$ exactly $m-1$
times, and so on. Using $D_i\le D$ and $J_m\ge0$ gives
\[
 \frac8m\sum_{i=0}^{m-1}A(W_i)\ \le\ \frac8m J +4(m+1)D .
\]
To bound the coefficient of $J$ by 2 we need $m\ge4$. To bound the
coefficient of $D$ by 20 we need $m\le4$.
At $m=4$ the sum of the four $A(W_i)$ is $J-J_4+4D+3D_1+2D_2+D_3$. Averaging
\eqref{eq:identity} and keeping every difference gives
\begin{equation}\label{eq:sum}
 \gap=\underbrace{\frac14\sum_{i=0}^{3}G(W_i)}_{\text{four path estimates}}+
 2\bigl[J_4+3(D-D_1)+2(D-D_2)+(D-D_3)\bigr].
\end{equation}
Every term is nonnegative. This proves the weak bound. To have equality,
\emph{all four} path estimates must be tight, and $D_1$ must equal $D$.
\newpage
\section{How two draws detect a hidden dependence}\label{sec:strict}
Suppose that two tosses of a coin are independent when we can see either
of two cards. Must they remain independent when we hide both cards?

Choose with equal probability between two coins whose chances of heads are
$1/4$ and $3/4$. Write the chosen coin's chance of heads on two cards,
then toss that coin twice. With either card visible, the first toss tells
us nothing about the second. Hide both cards and a head favors the $3/4$
coin.

\newcommand{\faceup}[3]{\begin{scope}[shift={(#1,#2)}]
 \draw[rounded corners=2pt,line width=.7pt,ink,fill=white] (-.40,-.45) rectangle (.40,.45);
 \node[font=\small] at (0,0) {$#3$};\end{scope}}
\newcommand{\facedown}[2]{\begin{scope}[shift={(#1,#2)}]
 \draw[rounded corners=2pt,line width=.7pt,ink,fill=white] (-.40,-.45) rectangle (.40,.45);
 \fill[rounded corners=1.1pt,teal] (-.318,-.365) rectangle (.318,.365);
 \draw[white,line width=.75pt] (0,.22)--(.175,0)--(0,-.22)--(-.175,0)--cycle;
 \fill[white] (0,0) circle (1.6pt);\end{scope}}
\begin{center}
\leavevmode\pdftextstart{(After a first head, the chance of another head stays at 1/4 or 3/4 if either card shows the bias. With both cards hidden, it rises from 1/2 to 5/8.)}%
\begin{tikzpicture}[x=1cm,y=1cm]
\node[font=\small\itshape,muted] at (7.32,.62){Chance of heads on toss 2};
\draw[rulegray] (3.10,.34)--(11.55,.34);
\node[font=\small\bfseries,muted] at (1,0){Cards};
\node[font=\small\bfseries,muted] at (5.08,0){Before toss 1};
\node[font=\small\bfseries,muted] at (9.55,0){After a first head};
\draw[rulegray] (-.38,-.35)--(12.1,-.35);
\faceup{.50}{-1}{1/4}\facedown{1.50}{-1}
\facedown{.50}{-2.22}\faceup{1.50}{-2.22}{3/4}
\facedown{.50}{-3.44}\facedown{1.50}{-3.44}
\foreach \y/\l/\q in {-1/1/4,-2.22/3/4,-3.44/1/2}{
 \node at (5.08,\y) {$\l/\q$};
 \draw[->,muted,line width=.62pt] (6.3,\y)--(8,\y);}
\node at (9.55,-1) {$1/4$};
\node at (9.55,-2.22) {$3/4$};
\node[text=teal,font=\bfseries] at (9.55,-3.44) {5/8};
\draw[rulegray] (-.38,-4.08)--(12.1,-4.08);
\end{tikzpicture}\pdftextstop
\end{center}
\figline{\figtag{3}Each row is a separate experiment. Both cards carry the same number.
If either one is visible, a head on toss 1 leaves the prediction unchanged.}
\noindent
When both cards are hidden, the two
coins start out equally likely. A first head makes the $3/4$ coin three times
as likely as the $1/4$ coin. Indeed,
\[
 \Pr(\mathrm{HH})=\tfrac12[(1/4)^2+(3/4)^2]=5/16,\qquad
 \Pr(\text{second head}\mid\text{first head})=\frac{5/16}{1/2}=\frac58 .
\]

\ask{When can the prediction stay the same?}
For any outcome, the chance it happens twice is the mean of a square.
Independence would make it the square of the mean. The difference is
exactly the variance of the hidden probability.

\begin{lemma}[Two draws]\label{lem:twin}
Conditional on $B$, let $Y,Y'$ be independent draws from the same law.
Let $T$ be a function of $B$. If $Y,Y'$ are also independent given $T$,
then the conditional law of $Y$ given $B$ depends only on $T$.
\end{lemma}
\begin{proof}
For each $y$, put $p_y=\Pr(Y=y\mid B)$. Conditioning first on $B$ and
then using independence given $T$ gives
\[
 \mathbb E[p_y^2\mid T]=\Pr(Y=Y'=y\mid T)=\mathbb E[p_y\mid T]^2 .
\]
Thus $\operatorname{Var}(p_y\mid T)=0$, so $p_y=\Pr(Y=y\mid T)$ almost surely.
There are only finitely many $y$, so the whole conditional law agrees.
\end{proof}
\noindent
On the path, keep $C$ in view. The cards stand for $X_0,X_2$, and
the two tosses for $X_1,R_1$. The cards need not be identical.
We must check separately what happens when we hide both.
\newpage
\subsection{Why equality is impossible}\label{sec:why}
\begin{theorem}[Strict path inequality]\label{th:path}
Every finite perfect path scheme satisfies $\gap>0$.
\end{theorem}
\begin{proof}
Suppose $\gap=0$. Take the product with the reflected scheme as in
Section~\ref{sec:path}. Equation~\eqref{eq:sum} writes zero as a sum of
nonnegative terms. Even one strict estimate in \eqref{eq:one} would
make the sum positive. Thus $G(W_i)=0$ for $i=0,1,2,3$.
Subtracting \eqref{eq:identity} at $W_1$ from the same identity at $W_0$ gives
$A(W_0)=A(W_1)$. The term $3(D-D_1)$ in \eqref{eq:sum} gives $D_1=D$.
We will use $D_1=D$ while one share is visible and $A(W_0)=A(W_1)$
when both are hidden.

\topic{Keep either share}
In \eqref{eq:loss} with $i=1$, the two terms on the right sum to zero,
so each vanishes. Thus $X_1$ and $R_1$ are independent given $(X_0,C)$,
and also given $(X_2,C)$. Apply Lemma~\ref{lem:twin} with
$B=(X_0,X_2,C)$ and these two choices of $T$. Keeping $X_0$ and $C$
already gives the full conditional law of $X_1$, so
$I(X_1;X_2\mid X_0,C)=0$. Keeping $X_2$ gives
$I(X_1;X_0\mid X_2,C)=0$. Thus $D=0$.

\topic{Hide both shares}
The coin example warns that both shares might still carry the same
clue. Here the equality $A(W_0)=A(W_1)$ rules this out. On revealing
$R_1$, the first term of $A$ falls by $I(X_1;R_1\mid C)$, since
$H(X_1\mid B,R_1)=H(X_1\mid B)$. The last two terms rise by
$D$ in total because $R_1$ and $X_1$ have the same joint law with $B$. Therefore
\[
 I(X_1;R_1\mid C)= A(W_0)-A(W_1)+D=0 .
\]
Now use Lemma~\ref{lem:twin} with $T=C$ alone.
It gives $A(W_0)=I(X_1;X_0,X_2\mid C)=0$.
Equality in \eqref{eq:one} at $W_0$ reduces to $0=2J$.

\topic{Return to the endpoints}
Section~\ref{sec:path} now gives $H_5\ge2h$, and reflection gives
$H_0=H_5$. Adding seat 2 to the unqualified group $\{3,4,5\}$
recovers the secret, so $H_2\ge I(S;X_2\mid C,X_5)=h$.
By reflection $H_3\ge h$.
Hence the sum in \eqref{eq:gap} is at least $116h$, exceeding $100h$.
\end{proof}

\begin{center}
\leavevmode\pdftextstart{(Under equality, seat 0 and seat 5 would each contribute at least 50h. Seats 2 and 3 would each add at least 8h.)}%
\begin{tikzpicture}[x=.116cm,y=1cm,font=\small]
\draw[teal,fill=teal] (0,0) rectangle (100,.66);
\draw[white,line width=.8pt] (50,0)--(50,.66);
\foreach \i/\p in {0/25,5/75}{\node[text=white] at (\p,.33) {Seat \i\quad $25\cdot2h=50h$};}
\draw[ink,fill=white,line width=.8pt] (100,0) rectangle (116,.66);
\draw[ink,line width=.7pt] (108,0)--(108,.66);
\foreach \p in {104,112}{\node at (\p,.33) {$8h$};}
\draw[muted,line width=.7pt] (0,-.1)--(0,-.24)--(100,-.24)--(100,-.1);
\node[muted] at (50,-.57) {Equality would allow $100h$ in total};
\draw[muted,line width=.7pt] (100,.76)--(100,.90)--(116,.90)--(116,.76);
\node[muted] at (108,1.23) {Seats 2 and 3};
\end{tikzpicture}\pdftextstop
\end{center}
\figline{\figtag{4}Contributions forced by the assumption $\gap=0$.
The two ends would use all $100h$.
Seats 2 and 3 would still add at least $16h$. This contradiction proves
strictness without giving a uniform gap.}

\begin{proof}[Proof of Theorem~\ref{th:circle}]
Fix $X_{s+6}$ at each value of positive probability. Theorem~\ref{th:path}
applies to the path $s,\ldots,s+5$ with the same secret entropy $h$.
Averaging gives \eqref{eq:local} with $H(X_i\mid X_{s+6})$ in place of
$H_i$. Since $H(X_i)\ge H(X_i\mid X_{s+6})$ and the weights are
positive, the strict inequality holds for the original shares.
\end{proof}
\newpage
\section{The exact width of a linear share}\label{sec:linear}
Suppose the secret is eight symbols over $\F_3$. Can every participant
store a linear share in twelve symbols? The answer is no. Thirteen
suffice. The field matters because an encoder that works over one
field can lose information when its coefficients are reduced modulo
another prime.

\topic{The linear model}
Let $K$ be a finite field and $d\ge1$. The dealer draws a vector
$z$ with full support on $K^N$. The secret $Pz$ is uniform on $K^d$.
Participant $i$ receives $L_i z$, where $P$ and the $L_i$ are linear.
The width of that share is $\dim\operatorname{im}L_i$, the number of
field symbols in coordinates for the image. Write $L_U$ for the maps of
participants in $U$ stacked in order.

\begin{theorem}[Prescribed field and dimension]\label{th:width}
For the seven-participant circle, a perfect linear scheme over $K$ with
secret dimension $d$ can fit every share in $w$ symbols if and only
if $w\ge\ceil{8d/5}$.
\end{theorem}
\noindent
Julsgaard \cite[Sections 3--4]{tj} proved the lower bound $8/5$ and
attained it for $d=5$ over $\F_{17}$. We give the proof of the
finite-width result from \cite{sk}. The construction must work for every
characteristic and handle remainders when $5$ does not divide $d$.

\subsection{Why twelve symbols cannot suffice}
We recall the duality argument in \cite{tj}. First, replace the dealer
law by the uniform law. For a qualified $U$, full support and recovery
imply $\ker L_U\subseteq\ker P$. For an unqualified $U$, the zero view
occurs with every secret by privacy, so $P(\ker L_U)=K^d$.
These facts suffice for the uniform law. In the second case, translating by
a suitable element of $\ker L_U$ bijects the fibers over any two secrets
at a fixed view.

The dual rule qualifies $U$ when its complement $\bar U$ is unqualified.
Linear duality \cite{jm} preserves the secret dimension and each upper
bound on share width. Indeed, form the code $\mathcal C$ of secret and
share tuples, writing each share in a basis of its image. In the orthogonal
code $\mathcal C^\perp$ the possible secrets at zero view on $U$ form
\[
 \{s':(s',0_U,x'_{\bar U})\in\mathcal C^\perp
           \text{ for some }x'_{\bar U}\}
     =\bigl(P(\ker L_{\bar U})\bigr)^\perp .
\]
To see this, $(s')^\top P$ must be in the row space of $L_{\bar U}$, or
equivalently vanish on its kernel. Taking $U$ empty gives every secret.
If $\bar U$ is unqualified the right side is $\{0\}$, so the dual
view determines the secret. Otherwise it is the whole space and the
uniform law on $\mathcal C^\perp$ gives privacy by the same translation
argument.

Which groups qualify in the dual rule? The complement $\bar U$ is
unqualified exactly when the seats in $U$ do not fit in an adjacent pair. This happens exactly when $U$ contains two nonneighbors.
The dual graph is therefore the complement of the seven-cycle.
Delete any one participant. The remaining shares still realize the
induced graph, the complement of a six-vertex path. This is graph
$\Gamma_{93}$ in Farr\`as, Kaced, Mart\'in and Padr\'o
\cite[EUROCRYPT version, Table 3]{farras}. In their labeling the
missing edges form the path $4,1,3,6,2,5$. Their bound gives
$5w\ge8d$ if every share has width at most $w$. Thus $w\ge\ceil{8d/5}$.
For $d=8$ this rules out twelve, since $60<64$.
\newpage
\subsection{Building the shares}\label{sec:blocks}
For our eight-symbol example, split the secret into blocks of five and
three symbols. We will use the blocks \emph{Five B} and \emph{Three} below.
They use independent dealer randomness and give $8+5=13$ symbols per share.
Why are there two choices for a block of five?

\begin{center}
\begin{tabular*}{.97\linewidth}{@{\extracolsep{\fill}}lrrrrr@{}}
\toprule
Block & Secret $d$ & Width $w$ & Dealer dimension $N$ & $a$ & $b$\\
\midrule
One     &1&2&11&1&1\\
Three   &3&5&27&1&1\\
Five A  &5&8&43&1&21\\
Five B  &5&8&43&5&5\\
\bottomrule
\end{tabular*}
\end{center}
\noindent
Each block uses an integer matrix $L$ with $7w$ rows in seven groups
of $w$. The dealer draws $z$ uniformly in $K^N$, takes its first $d$
coordinates as the secret, and distributes the corresponding groups of
$Lz$. Thus $P=[I_d\ 0]$. The encoders are from \cite{sk}, with related
constructions in \cite{code}.

\topic{Two checks on the same matrix}
For each of the seven minimal qualified groups $U$ and fourteen maximal
unqualified groups $V$ there are integer matrices satisfying
\begin{equation}\label{eq:blocks}
             D_U L_U=aP,\qquad L_V T_V=0,\qquad PT_V=bI_d .
\end{equation}
Here $D_U$ is $d\times 5w$ and $T_V$ is $N\times d$. The sets $U$ omit
two neighbors, the sets $V$ two nonneighbors. This covers all cases
because among any three omitted seats there are two nonneighbors.

If $a$ is nonzero in $K$, applying $a^{-1}D_U$ recovers the secret.
If $b$ is nonzero, changing the secret by $\delta$ is as simple as
translating $z$ by $b^{-1}T_V\delta$. This leaves the view of $V$
unchanged. Each secret therefore occurs equally often at that view.
Larger qualified groups inherit recovery and smaller unqualified groups
inherit privacy.

\topic{Choosing the blocks}
Five A works unless the characteristic divides 21. In characteristics
3 and 7 take Five B, where both scales are 5. This is why our example
over $\F_3$ uses Five B. The smaller blocks work
in every characteristic. For $d=5q+r$, use $q$ independent five-symbol
blocks and complete the construction as follows.
\begin{center}
\begin{tabular*}{.96\linewidth}{@{\extracolsep{\fill}}lccccc@{}}
\toprule
Remainder $r$ & 0 & 1 & 2 & 3 & 4\\
\midrule
Extra blocks & None & One & Two copies of One & Three & Three and One\\
Extra width & 0 & 2 & 4 & 5 & 7\\
\bottomrule
\end{tabular*}
\end{center}
\noindent
Each extra width is $\ceil{8r/5}$. Independence gives privacy for the
concatenation, and each block decodes separately. Thus the largest
width is at most $8q+\ceil{8r/5}=\ceil{8d/5}$, proving Theorem~\ref{th:width}.

Appendix~\ref{app:blocks} gives the four encoders and a worked check.
The accompanying program \texttt{encoders.py} verifies all the identities
in \eqref{eq:blocks} by integer multiplication.
\newpage
\section{Other alphabets and the remaining question}
Over $\mathbb Z/15\mathbb Z$, the scale 21 of Five A is not invertible.
Neither is the scale 5 of Five B. But use Five A modulo 5 and Five B
modulo 3 and both checks work. For corresponding entries $x$ and $y$,
take $6x+10y$ modulo 15. It reduces to $x$ modulo 5 and $y$ modulo 3.

\begin{corollary}\label{cor:group}
Let $G$ be a nontrivial finite abelian group and $d\ge1$.
Draw a uniform vector in $G^N$ and use its first $d$ entries as the secret.
Among perfect schemes for the seven-participant circle whose shares are
lists of integer linear combinations of the entries, the minimum largest
number of group elements in a share is $\ceil{8d/5}$.
\end{corollary}
\begin{proof}
Collect the 3- and 7-primary components of $G$ in $G_1$ and the
remaining components in $G_2$. Use Five B on $G_1$ and Five A on $G_2$.
On each factor the required multiplications by $a,b$ are automorphisms,
so the proof of \eqref{eq:blocks} applies. Both matrices have the same
dimensions. The exponents of the factors are coprime, so the Chinese
remainder theorem combines each pair of corresponding entries into a
single integer. One and Three work on all of $G$.

Take a prime $p$ dividing $|G|$. The group $G$ has both a subgroup
and a quotient isomorphic to the additive group of $\F_p$.

\emph{Recovery.} Restrict dealer inputs to the subgroup. Every such input
had positive probability, so the original decoder still works. On this subgroup all coefficients reduce modulo~$p$.

\emph{Privacy.} Project the original inputs onto the quotient. They
remain uniform, and projecting the secret and an unqualified view
separately preserves their independence. The same coefficients act
modulo $p$ on the quotient.

The resulting matrices over $\F_p$ meet both conditions with no
increase in width. Theorem~\ref{th:width} gives the lower bound.
\end{proof}

\subsection*{Can finite schemes approach the lower endpoint?}
For uniform secrets, let $c(5,7)$ be the infimum of the ratio
$(\max_i \log_2|\operatorname{supp} X_i|)/h$ over finite perfect schemes
on the circle. Since $H_i\le\log_2|\operatorname{supp} X_i|$,
Theorems~\ref{th:circle} and~\ref{th:width} imply
\[
                     \frac{50}{33}\le c(5,7)\le\frac85 .
\]
Every finite scheme lies strictly above $50/33$. Lemma~\ref{lem:twin}
uses a variance that is exactly zero. It gives no uniform separation.

Suppose a sequence approaches $50/33$. Rotate uniformly, then fix
share 6 at a value drawn from its law. Conditioning cannot increase mean entropy, so
\[
 0<\mathbb E[\gap/h]\le 66\,\frac{\sum_i H_i}{7h}-100\longrightarrow0 .
\]
Some path therefore has $\gap/h$ at most this mean. Pairing it with
its reflection preserves the ratio.

On a symmetric path, $H_2,H_3\ge h$ give $50H_5\le84h+\gap$.
Together with $2h\le H_5+J$ this forces $J/h\ge8/25-\gap/(50h)$.
So $J/h$ must stay away from zero. Can the two draws force
$J/h$ to tend to zero when $\gap/h$ does?
\newpage
\section*{Notes on the proof and its sources}
\phantomsection\addcontentsline{toc}{section}{Notes on the proof and its sources}
\noindent
Julsgaard \cite{tj} proved the weak path inequality, identified the
Shannon coefficients, gave the reduction from the circle and established
the exact linear ratio. Kapre \cite{sk} proved that a finite scheme
cannot attain the ratio $50/33$ for the largest alphabet on the circle.
That paper also gave the integer encoders and exact width result. The strict inequality on the path gives the placement
conclusion here and extends to longer circles (Appendix~\ref{app:count}).

\topic{Related bounds}
Julsgaard \cite[Section 4.1]{tj} also bounds the ratio for schemes
defined by normal subgroups. Jung gives linear constructions for runs
of nine out of eleven and eleven out of thirteen \cite{odd}.
For runs of five his Shannon bound is $3/2$ at $n=7$ \cite[Table 1]{shannon}.
His $79/36$ bound requires $n\ge20$ \cite[Section 4]{window}.

\topic{Acknowledgments}
We thank L\'aszl\'o Csirmaz for suggesting that we copy $X_1$ alone and
for his comments on the exposition. We used OpenAI Codex to help develop
the proofs and constructions, prepare the manuscript and write the
verification programs.

\topic{Supplementary material}
From the extracted source, run \mbox{\texttt{python3 -IB anc/verify.py}}
to check the arithmetic in Appendices~\ref{app:cert} and~\ref{app:blocks}
and the common information certificates of \cite{tj}. The ancillary
files include the witnesses for \eqref{eq:blocks}.

\newpage
\appendix
\section{Checking the path estimate}\label{app:cert}
To compute $G(W)$ in \eqref{eq:identity}, read a digit $i$ as
$X_i$ and a string of labels as a tuple. Thus the first row on the left
contributes $4I(X_0;X_1\mid X_4,X_5)$. The two halves make a single
sum. Each weight is 66 times the corresponding weight in
\cite[Appendix B, Table 5]{tj}. We handle the extension term there
separately with actual draws in Section~\ref{sec:draws}.

\topic{The extra randomness}
The columns headed $c$ give the contribution of each weighted term
to the coefficient of $c=H(W\mid X_0,X_2,C)$. A dot means zero.
\begin{center}
\begingroup\renewcommand{\arraystretch}{1.08}
\begin{tabular*}{.94\linewidth}{@{\extracolsep{\fill}}rlr@{\hspace{2.8em}}rlr@{}}
\toprule
Weight & Term & $c$ & Weight & Term & $c$\\
\midrule
4 & $I(0;1\mid 45)$ & $\cdot$ & 10 & $I(0;5\mid 34)$ & $\cdot$\\
4 & $I(0;1\mid 4S)$ & $\cdot$ & 12 & $I(1;3\mid S)$ & $\cdot$\\
4 & $I(0;2\mid 1S)$ & $\cdot$ & 12 & $I(2;3\mid 4S)$ & $\cdot$\\
4 & $I(0;3\mid 1245S)$ & $\cdot$ & 16 & $I(0;3\mid 45)$ & $\cdot$\\
4 & $I(0;5\mid 34W)$ & $\cdot$ & 16 & $I(0;5\mid 1234S)$ & $\cdot$\\
\addlinespace[4pt]
4 & $I(1;2\mid S)$ & $\cdot$ & 16 & $I(3;W\mid 1245S)$ & $\cdot$\\
4 & $I(1;3\mid 045S)$ & $\cdot$ & 20 & $I(0;4\mid 5S)$ & $\cdot$\\
4 & $I(2;3\mid 14S)$ & $\cdot$ & 20 & $I(0;5\mid S)$ & $\cdot$\\
4 & $I(2;5\mid 34W)$ & $\cdot$ & 22 & $H(0\mid 12345SW)$ & $22$\\
4 & $I(5;W\mid 04)$ & $\cdot$ & 22 & $I(0;2\mid 13)$ & $\cdot$\\
\addlinespace[4pt]
4 & $I(5;W\mid 24)$ & $\cdot$ & 22 & $I(0;2\mid 345S)$ & $\cdot$\\
8 & $I(0;2\mid 345SW)$ & $-8$ & 26 & $I(0;3\mid 1S)$ & $\cdot$\\
8 & $I(1;S\mid 345W)$ & $\cdot$ & 28 & $H(5\mid 01234SW)$ & $\cdot$\\
8 & $I(2;W\mid 1345S)$ & $\cdot$ & 30 & $I(0;1\mid S)$ & $\cdot$\\
8 & $I(5;W\mid 134)$ & $\cdot$ & 30 & $I(0;W\mid 1235S)$ & $-30$\\
\bottomrule
\end{tabular*}
\endgroup
\end{center}
\noindent
For example, $8I(0;2\mid345SW)$ contributes $-8c$. Of its four
joint entropies, only $H(02345SW)$ contains $0,2,W$ together, and it
has a minus sign. In total we get $-8+22-30=-16$.

\topic{Checking all coefficients}
Expand each conditional information using
\[
 I(U;V\mid Z)=H(U,Z)+H(V,Z)-H(Z)-H(U,V,Z).
\]
In every entropy with $W$ insert $C=(X_3,X_4)$. When both 0 and 2
are present as well, remove $W$ and add $c$. This is valid even when
the secret is present, since the extra randomness is independent of the
original variables given $B$.

Remove $S$ from any view containing a qualified set. In an unqualified
view without $W$, remove $S$ and add $h$. If $W$ remains in an
unqualified view, keep the joint entropy intact. Reflect only tuples
of original shares. Collecting terms now gives
\[
 G(W)=25(H_0+H_5)+8(H_2+H_3)-100h-20D-2J+8A(W).
\]
The script \texttt{path.py} performs this addition over the integers and
repeats the check with each row deleted in turn.
\newpage
\section{How many shares must be large?}\label{app:count}
\noindent
\textbf{\color{teal}Longer circles.}
Let $n=k+j$, $j\ge2$, $k\ge2j+1$, and require $k$ consecutive
participants. As in \cite{tj}, keep $0,1,j,j+1,2j,2j+1$ and fix the
other shares. A group is qualified when its omitted seats fit in $j$
consecutive positions. Between successive retained seats the gaps are
$1,j-1,1,j-1,1$, followed by a closing gap of at least $j$.
Two successive interior gaps sum to $j$. So exactly the five interior
pairs may be omitted, and no triple may be omitted. The fixed set is
unqualified. This gives the path rule of Section~\ref{sec:path}.

Applying Theorem~\ref{th:path} conditionally and rotating gives the
same strict average bound. Every translate of $\{0,j,j+1,2j+1\}$
contains a large share. Each seat occurs in four translates, so at
least $\ceil{n/4}$ shares are large.

\topic{A sharper count for two omissions}
For $j=2$ put $D_*=\{0,2,3,5\}$ modulo $n$. A large share at $a$
meets the translates starting at $a-D_*=(a-5)+D_*$. We must therefore
cover all starting positions by translates of $D_*$.
\begin{theorem}\label{th:cover}
For $n\ge7$ the minimum number of translates covering all $n$ positions is
\[
 \ceil{n/4}+
 \begin{cases}
 1 &\text{if } n\equiv 3\pmod 4\text{ and }n\ge11,\\
 0 &\text{otherwise}.
 \end{cases}
\]
\end{theorem}
\begin{proof}
Each translate covers four positions. For $n=7$ use starts $0,1$.
It remains to rule out $q+1$ translates when $n=4q+3\ge11$.
If $q+1$ translates sufficed, exactly one position would be covered twice,
all others once. The positive differences in $D_*$ are $1,2,2,3,3,5$.
A separation of 2 or 3 gives two intersections. Since $n\ge11$,
a single intersection requires distance 1 or 5.

\emph{Distance 1.} They cover seven consecutive positions. Another
translate cannot cross this interval without meeting it, since its span
is five. The remaining interval has length at least four. Its first
position must be a start, and so must the second because $1\notin D_*$.
Those translates intersect, a second repetition.

\emph{Distance 5.} With starts 0 and 5 the union is
$\{0,2,3,5,7,8,10\}$. To cover 4 we must start at $4,2,1$ or $-1$.
Every choice meets the union again.

For $n=4q+r\ge8$, $0\le r<4$, use starts $0,4,\ldots,4q-4$.
They cover 0, every position from 2 to $4q-1$, and $4q+1$ modulo $n$.
Add $4q$ for $r>0$ and also $4q+2$ for $r=3$.
\end{proof}
\noindent
The count drops from four at $n=11$ to three at $n=12$, where starts
$0,4,8$ fit exactly. For a uniform $33t$-bit secret, $t$ a positive
integer, at least the stated number of shares need $50t+1$ bits or more
of fixed-length storage. By the strict average bound, total storage is at least $50tn+1$ bits.
The count is exact for the covering problem. Realizing a cover by a
perfect scheme is a separate question.
\newpage
\section{Reconstructing the integer encoders}\label{app:blocks}
These tables specify the matrices $L$ in Section~\ref{sec:blocks} without
the companion files. Number rows and columns from 1. Participant $i$
holds rows $iw+1$ through $(i+1)w$. The first $d$ columns multiply
the secret, and the other columns multiply the dealer's independent
random symbols.

\topic{Reading the tables}
A dot means zero and a bar means minus, so $\pdftextstart{(barred 3)}\overline{3}\pdftextstop=-3$.
Column labels mark the start of each group of five and the final column. Fill the unlisted rows in increasing order with
$e_{d+1},e_{d+2},\ldots,e_N$, the successive coordinate rows of length $N$.
For Five B only, multiply each of these unlisted rows by 5.
\newcommand{\matrow}[1]{\makebox[19pt][l]{\textbf{\color{teal}#1}}}
\newcommand{\coef}[1]{\makebox[14pt][r]{#1}}
\newcommand{\widecol}[1]{\makebox[13.4pt][r]{#1}}
\newcommand{\pdot}{{\color{muted}$\cdot$}}
\newif\iflongmatrix
\newcommand{\entryval}[1]{%
  \ifnum#1=0\relax\pdot\else
    \ifnum#1<0\relax$\overline{\number\numexpr-#1\relax}$\else#1\fi
  \fi}
\newcommand{\columnlabels}[1]{%
  \begingroup\color{muted}%
  \renewcommand{\matrow}[1]{\makebox[19pt][l]{Row}}%
  \renewcommand{\entryval}[1]{%
    \ifnum\numexpr(\pos-1)/5*5\relax=\numexpr\pos-1\relax
       \scalebox{.87}[1]{\textbf{\pos}}%
    \else\ifnum\pos=#1\relax\scalebox{.87}[1]{\textbf{\pos}}\fi\fi}%
  \integerrow{0}{1,...,#1}\endgroup}
\newcommand{\integerrow}[2]{%
  \ifnum#1>0\relax\pdftextstart{(#1 #2)}\fi
  \matrow{#1}%
  \foreach \val [count=\pos] in {#2}{%
    \ifnum\pos>1\relax
      \ifnum\numexpr(\pos-1)/5*5\relax=\numexpr\pos-1\relax\kern2.6pt\fi
    \fi
    \let\entrywidth\coef
    \iflongmatrix
      \ifnum\pos=16\relax\let\entrywidth\widecol\fi
      \ifnum\pos=22\relax\let\entrywidth\widecol\fi
      \ifnum\pos=28\relax\let\entrywidth\widecol\fi
      \ifnum\pos=29\relax\let\entrywidth\widecol\fi
    \fi
    \entrywidth{\entryval{\val}}%
  }\ifnum#1>0\relax\pdftextstop\fi\par}
\par\medskip\noindent{\bfseries\color{teal}One}\hfill{\small $14\times 11$}\par\nobreak
\begingroup\setlength{\parskip}{0pt}\setlength{\parindent}{0pt}
\small\renewcommand{\coef}[1]{\makebox[18pt][r]{#1}}
\smallskip
\columnlabels{11}
\vskip2pt\hrule height .4pt\vskip4.2pt
\integerrow{10}{-1,-1,0,0,-1,-1,0,-1,-1,0,0}
\integerrow{12}{2,1,0,1,1,1,1,0,1,-1,0}
\integerrow{13}{-1,0,-1,-1,0,-1,-1,0,-1,0,0}
\integerrow{14}{-1,-1,0,-1,-1,0,-1,0,0,0,-1}
\vskip3.5pt\hrule height .4pt\endgroup

\topic{One decoder and one privacy check}
For One, rows 1 through 9 are $e_2,\ldots,e_{10}$ and row 11 is
$e_{11}$. Let $\ell_r$ be row $r$ of $L$. When seats $0,1$ are
absent the ten available rows are 5 through 14. They satisfy
\[
 -\ell_5-\ell_8+\ell_9+\ell_{11}+\ell_{12}+\ell_{14}=e_1 .
\]
When seats $0,2$ are absent instead, add the column
$(1,0,1,0,0,-1,-1,0,0,0,0)^\top$ to $z$. The first coordinate rises
by one. Only rows belonging to seats 0 or 2 can change. Multiples of
this column realize every secret change without altering the view.

\par\medskip\noindent{\bfseries\color{teal}Three}\hfill{\small $35\times 27$}\par\nobreak
\begingroup\setlength{\parskip}{0pt}\setlength{\parindent}{0pt}
\small
\smallskip
\columnlabels{27}
\vskip2pt\hrule height .4pt\vskip4.2pt
\integerrow{22}{-1,0,-1,0,0,1,1,1,0,1,0,1,1,0,1,-1,1,0,1,-1,0,0,0,0,0,0,0}
\integerrow{23}{0,0,-1,0,0,1,0,0,0,1,0,0,0,0,1,0,1,-1,1,0,-1,-1,0,0,0,0,0}
\integerrow{24}{0,-1,-1,0,0,1,1,0,1,1,0,1,0,1,1,0,0,0,1,0,0,0,-1,0,0,0,0}
\integerrow{28}{0,0,0,0,0,-1,0,0,0,0,0,0,0,0,0,0,-1,0,0,0,0,0,0,0,-1,0,0}
\integerrow{29}{0,0,0,0,0,0,-1,0,0,0,0,0,0,0,0,0,0,-1,0,0,0,-1,0,0,0,0,0}
\integerrow{30}{0,0,0,0,0,0,0,-1,0,0,0,0,-1,0,0,0,0,0,0,0,0,0,-1,0,0,0,0}
\vskip2.8pt
\integerrow{31}{0,0,0,0,0,0,0,0,-1,0,0,0,0,-1,0,0,0,0,0,0,0,0,0,-1,0,-1,0}
\integerrow{32}{0,0,0,0,0,0,0,0,0,-1,0,0,0,0,-1,0,0,0,-1,0,0,0,0,0,0,0,-1}
\integerrow{33}{1,0,1,-1,0,-1,-1,-1,0,-1,-1,-1,-1,0,-1,1,-1,0,-1,0,0,0,0,0,0,0,0}
\integerrow{34}{0,0,1,0,0,-1,0,0,0,-1,0,-1,0,0,-1,0,-1,1,-1,0,0,1,0,0,0,0,0}
\integerrow{35}{0,1,1,0,-1,-1,-1,0,-1,-1,0,-1,0,-1,-1,-1,0,0,-1,0,0,0,1,0,0,0,0}
\vskip3.5pt\hrule height .4pt\endgroup

\topic{Checking the other cases}
For each qualified $U$ of size five, test whether each row of $aP$ is an
integer combination of the rows of $L_U$. For an unqualified $V$ of
size five, test whether each column of $\binom{0}{bI_d}$ is an integer
combination of the columns of $\binom{L_V}{P}$. These are precisely
the two integer systems in \eqref{eq:blocks}. Both tests can be made by
integer elimination. The companion archive supplies solutions to all
84 systems. A second check, \texttt{reconstruct.py}, uses the signed rows in
the \LaTeX{} source and no stored solutions.
\newpage
\subsection*{The two five-symbol encoders}
Both use the same row positions. The first 32 rows are $e_6$ through
$e_{37}$ for Five A and $5e_6$ through $5e_{37}$ for Five B.
Rows $36,37,40,41,45,46$ continue the sequence through column 43.
The tables give the other 18 rows. A bar means minus, including $\pdftextstart{(barred 10)}\overline{10}\pdftextstop=-10$.
\par\medskip\noindent{\bfseries\color{teal}Five A}\hfill{\small $56\times 43$}\par\nobreak
\begingroup\setlength{\parskip}{0pt}\setlength{\parindent}{0pt}
\fontsize{9}{11.2}\selectfont\renewcommand{\coef}[1]{\makebox[9.1pt][r]{#1}}\longmatrixtrue
\smallskip
\columnlabels{43}
\vskip2pt\hrule height .4pt\vskip4.2pt
\integerrow{33}{0,0,-1,0,1,0,0,1,-1,0,0,0,-1,1,0,1,-1,2,2,0,-1,1,0,2,2,2,2,1,1,-1,1,0,1,0,0,0,0,0,0,0,0,0,0}
\integerrow{34}{1,1,0,-1,0,1,3,2,1,1,1,1,0,1,2,-1,1,1,0,1,0,-1,1,1,-1,1,0,0,1,-1,-3,-2,-2,-2,-1,-1,-1,0,0,0,0,0,0}
\integerrow{35}{0,0,1,0,0,0,0,0,1,0,0,0,1,0,0,0,1,-1,-1,0,1,0,-1,-1,-1,-1,-1,-1,0,0,-1,-1,-1,-1,0,0,0,0,0,0,0,0,0}
\integerrow{38}{0,-1,0,1,0,-1,-2,-1,0,-1,-1,-1,0,-1,-2,-1,0,-2,0,-1,0,-1,-1,-1,0,-2,0,-1,-2,1,2,2,2,1,0,1,1,0,0,0,0,0,0}
\integerrow{39}{0,1,-1,0,0,0,1,1,-1,0,0,0,-1,-1,0,0,-1,1,0,0,-1,0,0,0,0,1,0,1,0,0,0,0,0,1,0,-1,0,0,0,0,0,0,0}
\integerrow{42}{0,0,0,0,0,0,-1,0,0,0,0,0,0,0,0,0,0,0,0,0,0,0,0,-1,0,0,0,0,0,0,0,0,0,0,0,0,0,-1,0,0,0,0,0}
\vskip2.8pt
\integerrow{43}{0,0,0,0,0,0,0,-1,0,0,0,0,0,0,0,0,0,0,0,0,0,0,0,0,-1,0,0,0,0,0,-1,0,0,0,0,0,0,0,0,0,0,0,0}
\integerrow{44}{0,0,0,0,0,0,0,0,-1,0,0,0,0,0,0,0,-1,0,0,0,0,0,0,0,0,0,0,0,0,0,0,-1,0,0,0,0,0,0,0,0,0,0,0}
\integerrow{47}{-1,-1,1,0,-1,-1,-2,-3,0,-1,-1,-1,1,-1,-1,0,0,-2,-2,-1,1,0,0,-1,0,-2,-2,-1,-1,1,2,2,0,1,1,1,1,0,-1,0,-1,-1,-1}
\integerrow{48}{0,0,0,0,0,0,0,0,0,0,0,0,-1,0,0,0,0,0,0,0,-1,0,0,0,0,0,0,0,0,0,0,0,0,0,0,0,-1,0,0,-1,0,0,0}
\integerrow{49}{0,0,1,0,-1,0,0,-1,1,0,0,0,1,-1,-1,-1,1,-2,-2,0,1,-1,0,-2,-2,-2,-2,-1,-1,0,-1,0,-1,0,0,0,0,0,0,0,0,0,0}
\integerrow{50}{-1,-1,0,1,0,-1,-3,-2,-1,-1,-1,-1,0,-1,-2,0,-1,-1,0,-1,0,0,-1,-1,1,-1,0,0,-1,1,3,2,2,2,1,1,1,0,0,0,0,0,0}
\vskip2.8pt
\integerrow{51}{0,0,-1,0,0,-1,0,0,-1,0,0,0,-1,0,0,0,-1,1,1,0,-1,0,0,1,1,1,1,1,0,0,1,1,1,1,0,0,0,0,0,0,0,0,0}
\integerrow{52}{0,0,0,0,0,0,0,0,0,0,0,0,0,0,0,0,0,-1,0,0,0,0,0,0,0,-1,0,0,0,0,0,0,0,0,0,0,0,0,-1,0,0,-1,0}
\integerrow{53}{0,0,0,0,0,0,0,0,0,0,0,0,0,0,0,0,0,0,-1,0,0,0,0,0,0,0,-1,0,0,0,0,0,-1,0,0,0,0,0,0,0,0,0,-1}
\integerrow{54}{1,1,-1,0,1,1,2,3,0,0,1,1,-1,1,1,0,0,2,2,1,-1,0,0,1,0,2,2,0,1,-1,-2,-2,0,-2,-1,-1,-1,0,1,0,1,1,1}
\integerrow{55}{0,1,0,-1,0,1,2,1,0,1,0,1,0,1,2,1,0,2,0,1,0,1,1,1,0,2,0,1,1,-1,-2,-2,-2,-1,-1,-1,-1,0,0,0,0,0,0}
\integerrow{56}{0,-1,1,0,0,0,-1,-1,1,0,0,-1,1,1,0,0,1,-1,0,-1,1,0,0,0,0,-1,0,-1,0,0,0,0,0,-1,0,0,0,0,0,0,0,0,0}
\vskip3.5pt\hrule height .4pt\endgroup
\par\medskip\noindent{\bfseries\color{teal}Five B}\hfill{\small $56\times 43$}\par\nobreak
\begingroup\setlength{\parskip}{0pt}\setlength{\parindent}{0pt}
\fontsize{9}{11.2}\selectfont\renewcommand{\coef}[1]{\makebox[9.1pt][r]{#1}}\longmatrixtrue
\smallskip
\columnlabels{43}
\vskip2pt\hrule height .4pt\vskip4.2pt
\integerrow{33}{1,1,1,2,-3,-1,0,2,-2,-1,-1,-1,-4,-6,-8,-5,-2,-4,-1,-1,-4,-5,-3,-4,1,-4,-1,0,0,-1,5,7,3,4,4,4,4,0,0,0,0,0,0}
\integerrow{34}{1,1,1,-3,2,-1,0,-3,3,-1,-1,-1,1,4,2,-5,3,1,-1,-1,1,-5,2,1,1,1,-1,0,0,-1,0,-3,-2,-1,-1,-1,-1,0,0,0,0,0,0}
\integerrow{35}{-2,3,-2,1,1,2,0,6,-1,2,2,2,3,2,6,5,-1,8,7,2,3,5,1,3,3,8,7,0,5,2,0,1,4,-3,2,2,2,0,0,0,0,0,0}
\integerrow{38}{-2,-2,3,1,1,-3,-5,-4,-1,-3,-3,-3,-2,-8,-9,-5,-1,-7,-3,-3,-2,-5,-4,-7,-7,-7,-3,-5,-10,2,0,1,4,2,-3,2,2,0,0,0,0,0,0}
\integerrow{39}{3,-2,-2,1,1,-3,0,-4,-1,-3,-3,-3,-2,-3,-4,-5,-1,-7,-8,-3,-2,-5,-9,-2,-7,-7,-8,-5,-5,-3,-5,-4,-6,-3,-3,-8,-3,0,0,0,0,0,0}
\integerrow{42}{0,0,0,0,0,0,-5,0,0,0,0,0,0,0,0,0,0,0,0,0,0,0,0,-5,0,0,0,0,0,0,0,0,0,0,0,0,0,-5,0,0,0,0,0}
\vskip2.8pt
\integerrow{43}{0,0,0,0,0,0,0,-5,0,0,0,0,0,0,0,0,0,0,0,0,0,0,0,0,-5,0,0,0,0,0,-5,0,0,0,0,0,0,0,0,0,0,0,0}
\integerrow{44}{0,0,0,0,0,0,0,0,-5,0,0,0,0,0,0,0,-5,0,0,0,0,0,0,0,0,0,0,0,0,0,0,-5,0,0,0,0,0,0,0,0,0,0,0}
\integerrow{47}{-1,-1,-1,-2,-2,1,5,3,2,1,1,1,4,6,8,10,2,4,1,1,4,10,8,9,9,4,1,5,5,1,5,3,-3,1,1,1,1,0,-5,0,-5,-5,-5}
\integerrow{48}{0,0,0,0,0,0,0,0,0,0,0,0,-5,0,0,0,0,0,0,0,-5,0,0,0,0,0,0,0,0,0,0,0,0,0,0,0,-5,0,0,-5,0,0,0}
\integerrow{49}{-1,-1,-1,-2,3,1,0,-2,2,1,1,1,4,6,3,5,2,4,1,1,4,5,3,4,-1,4,1,0,0,-4,-5,-7,-3,-4,-4,-4,-4,0,0,0,0,0,0}
\integerrow{50}{-1,-1,-1,3,-2,1,0,3,-3,1,1,1,-1,-4,-2,0,-3,-1,1,1,-1,0,-2,-1,-1,-1,1,0,0,1,0,3,2,1,1,1,1,0,0,0,0,0,0}
\vskip2.8pt
\integerrow{51}{2,-3,2,-1,-1,-7,0,-6,1,-2,-2,-2,-3,-2,-6,-5,1,-8,-7,-2,-3,-5,-6,-3,-3,-8,-7,0,-5,-2,0,-1,-4,3,-2,-2,-2,0,0,0,0,0,0}
\integerrow{52}{0,0,0,0,0,0,0,0,0,0,0,0,0,0,0,0,0,-5,0,0,0,0,0,0,0,-5,0,0,0,0,0,0,0,0,0,0,0,0,-5,0,0,-5,0}
\integerrow{53}{0,0,0,0,0,0,0,0,0,0,0,0,0,0,0,0,0,0,-5,0,0,0,0,0,0,0,-5,0,0,0,0,0,-5,0,0,0,0,0,0,0,0,0,-5}
\integerrow{54}{1,1,1,2,2,-1,-5,-3,-2,-6,-1,-1,-4,-6,-8,-10,-2,-4,-1,-1,-4,-10,-8,-9,-9,-4,-1,-10,-5,-1,-5,-3,3,-6,-1,-1,-1,0,5,0,5,5,5}
\integerrow{55}{2,2,-3,-1,-1,3,5,4,1,3,-2,3,2,8,9,5,1,7,3,3,2,5,4,7,7,7,3,5,5,-2,0,-1,-4,-2,-2,-2,-2,0,0,0,0,0,0}
\integerrow{56}{-3,2,2,-1,-1,3,0,4,1,3,3,-2,2,3,4,5,1,7,8,-2,2,5,9,2,7,7,8,5,5,3,5,4,6,3,3,3,3,0,0,0,0,0,0}
\vskip3.5pt\hrule height .4pt\endgroup


\begingroup
\small
\begin{thebibliography}{10}
\setlength{\itemsep}{2.5pt}
\setlength{\parskip}{0pt}
\bibitem{hs} J. Herranz and G. S\'aez.
\doi{10.1007/s10623-025-01651-7}{$(k,n)$-Consecutive access structures}.
\emph{Designs, Codes and Cryptography} 93 (2025), 3543--3563.

\bibitem{tj} T. Julsgaard.
\doi{10.6084/m9.figshare.35151964.v2}{Cyclic secret sharing: entropy bounds and exact optima}.
Figshare 35151964, version 2 (2026). We use the main manuscript
\texttt{julsgaard-cyclic57.pdf}, Sections 3--6 and Appendix B.

\bibitem{sk} S. Kapre. Finite nonattainment and exact linear share widths on the
seven-person circle. Working manuscript, 3 December 2026.

\bibitem{jm} W.-A. Jackson and K. M. Martin.
\doi{10.1007/BF01388562}{Geometric secret sharing schemes and their duals}.
\emph{Designs, Codes and Cryptography} 4 (1994), 83--95.

\bibitem{farras} O. Farr\`as, T. Kaced, S. Mart\'in and C. Padr\'o.
\doi{10.1109/TIT.2020.3005706}{Improving the linear programming technique in the search for lower bounds in secret sharing}.
\emph{IEEE Transactions on Information Theory} 66 (2020), 7088--7100.
See also the \href{https://www.iacr.org/archive/eurocrypt2018/10822245/10822245.pdf}{EUROCRYPT version},
Section 4.2, Table 3.

\bibitem{code} S. Kapre with OpenAI Codex. AICR circle submissions
\href{https://github.com/crypto-conjura/crypto-conjura.github.io/pull/259}{\#259}
and \href{https://github.com/crypto-conjura/crypto-conjura.github.io/pull/260}{\#260} (2026).

\bibitem{odd} H. C. Jung. \doi{10.5281/zenodo.24983983}{Smaller linear shares for two odd circle-consecutive access structures}.
Zenodo 24983983, version 1.0.1 (2026).

\bibitem{shannon} H. C. Jung. \doi{10.5281/zenodo.24987663}{Exact information-ratio bounds for consecutive secret sharing: an $\F_3$-linear upper bound and full-space Shannon lower bounds}.
Zenodo 24987663, version 1.0.2 (2026).

\bibitem{window} H. C. Jung. \doi{10.5281/zenodo.24987709}{Entropy lower bounds for consecutive secret sharing}.
Zenodo 24987709, version 1.0.1 (2026), Section 4.

\bibitem{cs} L. Csirmaz.
\doi{10.3390/math14163015}{Revisiting the stability of the Ingleton inequality: a tropicalization-free approach}.
\emph{Mathematics} 14 (2026), 3015.
See also \href{https://arxiv.org/abs/2607.16773}{arXiv:2607.16773}, Lemma 1.
\end{thebibliography}
\endgroup
\end{document}